\documentclass[aps,prb,twocolumn,superscriptaddress,nofootinbib,floatfix]{revtex4-2}
\usepackage{amsmath,amssymb,bm,mathtools}
\usepackage{graphicx}
\usepackage[colorlinks=true,citecolor=blue,linkcolor=blue,urlcolor=blue]{hyperref}
\usepackage{microtype}

\newcommand{\kk}{\mathbf{k}}
\newcommand{\om}{\omega}
\newcommand{\Om}{\Omega}
\newcommand{\Tr}{\operatorname{Tr}}
\newcommand{\dd}{\mathrm{d}}
\newcommand{\I}{\mathbb{I}}

\begin{document}

% \title{Exceptional Points without Spectral Peak Coalescence and Reservoir-Controlled Spectral Peaks in a Floquet-Lindblad Model: An Exact Solution}
\title{Periodic Driving with Periodic Dissipation: Signatures of Floquet Exceptional Points in ARPES Spectra}

\author{Zhenlin Zhang}
\affiliation{Hefei National Research Center for Physical Sciences at the Microscale,
University of Science and Technology of China, Hefei, Anhui 230026, China}
\author{Enrico Perfetto}
\affiliation{Dipartimento di Fisica, Universit\`a di Roma Tor Vergata,
Via della Ricerca Scientifica 1, 00133 Rome, Italy}
\affiliation{INFN, Sezione di Roma Tor Vergata,
Via della Ricerca Scientifica 1, 00133 Rome, Italy}
\author{Gianluca Stefanucci}
\email{gianluca.stefanucci@roma2.infn.it}
\affiliation{Dipartimento di Fisica, Universit\`a di Roma Tor Vergata,
Via della Ricerca Scientifica 1, 00133 Rome, Italy}
\affiliation{INFN, Sezione di Roma Tor Vergata,
Via della Ricerca Scientifica 1, 00133 Rome, Italy}

\date{\today}

\begin{abstract}
Exceptional points (EPs) are characterized by the coalescence of complex eigenvalues and their eigenvectors, but their signatures in electronic spectra are not straightforward. We derive an exact periodic-steady-state solution for the retarded and lesser Green's functions of a driven two-band system coupled to independent and phase-coherent Lindblad reservoirs. 
Our results show that the coalescence of complex poles at an EP does not necessarily imply the merging of peaks in the total spectral function: the total conduction spectrum can remain double-peaked even at the EP. Photoemission introduces a further complication, as it probes occupied spectral weight, which depends additionally on the electronic populations. By varying reservoir injection and removal rates at fixed total broadening, we keep the non-Hermitian generator, its EPs, and the entire total spectral function unchanged, while the occupied conduction spectrum can change from a single peak to two peaks at the same EP, without changing the total electron occupation at the exceptional momentum.
These findings demonstrate that neither the number of photoemission peaks nor their splitting provides, by itself, an unambiguous signature of an EP. A more reliable spectroscopic identification requires analyzing momentum- and band-resolved spectral lineshapes, including linewidths and occupation effects, rather than relying on peak counting alone.

\end{abstract}

\maketitle

\section{Introduction}
\label{sec:introduction}

Exceptional points (EPs) are degeneracies of
non-Hermitian systems at which both complex
eigenvalues and their corresponding eigenvectors
coalesce~\cite{Heiss2012,Rotter2009,Ashida2020,
Bergholtz2021}.
Such degeneracies can emerge when a system is
coupled to an environment, giving rise to
dissipation and finite lifetimes, and have been
extensively studied in optical and other open
systems~\cite{MiriAlu2019,ElGanainy2018}.
In electronic systems, non-Hermitian quasiparticle
structures can also arise from interaction-induced
scattering, where finite quasiparticle lifetimes
are encoded in the complex poles of the retarded
Green's function~\cite{KoziiFu2024,Yoshida2019,
Kawabata2019}.
More recently, a many-body treatment of
dissipative electronic excitations has predicted
EPs in excitonic spectra~\cite{ZhangPRX2026}.

The concept of EPs can also be extended to
periodically driven systems.
A periodic electromagnetic field couples
electronic bands to their photon-dressed
replicas through Floquet hybridization,
leading to a modified quasienergy spectrum
\cite{Bukov2015,OkaKitamura2019,
RudnerLindner2020,GoldmanDalibard2014}.
When dissipation is present, the resulting
non-Hermitian Floquet dynamics can give rise
to EPs, at which complex quasienergies and
their corresponding Floquet modes coalesce~\cite{Gunderson2021,ZhangPRL2024,Mori2023}.

Identifying EPs from electronic spectroscopy,
however, presents a fundamental difficulty.
An EP is defined by the coalescence of
complex poles and their eigenvectors,
whereas spectral measurements probe
real-frequency spectral weight.
The positions and number of spectral maxima
depend on the full structure of the
Green's function, rather than on the
complex poles alone.
Consequently, the coalescence of two poles
does not necessarily imply the merging
of two spectral peaks.
In addition, photoemission spectroscopy probes only the occupied spectral weight~\cite{Freericks2009,Sentef2015,
gianluca2026exciton-prl}, so that the coalescence may be undetectable if only one state of the EP multiplet remains occupied.

In this work we address the unexplored relation between complex quasi-particle energies and photoemission signal in dissipative Floquet systems. To the best of our knowledge, this is the first treatment that accounts for both periodic driving {\em and} periodic dissipation, and provides an exact analytical solution to the problem.
We consider both independent and
phase-coherent injection and removal
channels, and derive the retarded and
lesser Green's functions in the
periodic steady state.

We formulate the problem within the
Keldysh framework for Lindblad dynamics
\cite{Sieberer2016,Stefanucci2024,
ZhangPRX2026}.
This formulation provides a unified
description of both equal-time electronic
populations and two-time correlation
functions.
In particular, the equal-time lesser
Green's function determines the one-particle
density matrix, while its two-time
components provide access to the retarded
and occupied spectral functions in their
frequency representation.
It therefore allows us to describe
reservoir-induced occupations and
dissipative spectral properties within
the same theoretical framework.

We use the exact solution to calculate
the occupied spectral functions relevant
to angle-resolved photoemission spectroscopy (ARPES) in a black-phosphorus
model.
We show that, although the non-Hermitian
generator, its EPs, and the entire total
spectral function remain unchanged under
a redistribution of injection and removal
rates, the total spectrum can exhibit two distinct
peaks at an EP, despite the coalescence
of the complex poles.
Moreover, the occupied spectrum
can change from a single peak to two peaks
at the same EP, without changing the total
electron occupation at the exceptional
momentum.
These results demonstrate that spectral
peak splitting is neither a necessary nor
a sufficient signature of an EP.
A more reliable spectroscopic identification
should also consider the full momentum-
and band-resolved spectral lineshapes,
including linewidths and occupation effects.

The paper is organized as follows.
In Sec.~\ref{sec:model}, we introduce the driven
two-band system and its Lindblad reservoirs.
Section~\ref{sec:solution} presents the exact
Green's functions in the rotating frame and
derives the EP condition.
In Sec.~\ref{sec:independent}, we introduce static
band-diagonal gain and loss and show how the
occupied spectrum can be controlled independently
of the retarded spectrum.
Section~\ref{sec:material} applies these results
to a black-phosphorus model and examines
their consequences for momentum-resolved
spectroscopy.
We summarize our conclusions in Sec.~\ref{sec:concl}.

\section{Driven two-band system with fermionic reservoirs}
\label{sec:model}

We set $\hbar=1$ throughout. Consider a pair of bands
$\mu=v,c$, with fermion annihilation operators
$\hat{d}_{\kk\mu}$ and dispersions $\epsilon_{\kk\mu}$.
Their coherent dynamics is described by~\cite{Lindblad1976, Gorini1976}
\begin{align}\label{eq:H}
\hat H(t)=\sum_{\kk}\Big[&
\sum_{\mu=v,c}\epsilon_{\kk\mu}
\hat{d}^\dagger_{\kk\mu}\hat{d}_{\kk\mu}
+P_{\kk}e^{-i\Om t}
\hat{d}^\dagger_{\kk c}\hat{d}_{\kk v}
\nonumber\\
&+P^*_{\kk}e^{i\Om t}
\hat{d}^\dagger_{\kk v}\hat{d}_{\kk c}\Big].
\end{align}
The monochromatic, interband rotating-wave coupling
$P_{\kk}$ may depend on momentum and pump polarization.
This model omits intraband acceleration, counter-rotating
terms, and interaction-induced self-energies.

The density operator $\hat\varrho$ evolves according to
\begin{align}\label{eq:lindblad}
\frac{\dd\hat\varrho}{\dd t}
=-i[\hat H(t),\hat\varrho]
+\sum_{\kk}\sum_{a}
\mathcal D[\hat{L}_{\kk a}(t)]\hat\varrho,
\end{align}
where
$\mathcal D[\hat{L}]\hat\varrho
=2\hat{L}\hat\varrho\hat{L}^\dagger
-\{\hat{L}^\dagger\hat{L},\hat\varrho\}$.
For each momentum, we consider four types of linear jump
operators:
\begin{subequations}\label{eq:jumps}
\begin{align}
\hat{L}_{\kk}^{\mathrm{out}}(t)
&=\eta_{\kk v}e^{-i\Om t/2}\hat{d}_{\kk v}
+\eta_{\kk c}e^{i\Om t/2}\hat{d}_{\kk c},
\label{eq:jumpsout}\\
\hat{L}_{\kk}^{\mathrm{in}}(t)
&=\bar\eta_{\kk v}^{*}e^{i\Om t/2}
\hat{d}^\dagger_{\kk v}
+\bar\eta_{\kk c}^{*}e^{-i\Om t/2}
\hat{d}^\dagger_{\kk c},
\label{eq:jumpsin}\\
\hat{L}_{\kk\mu}^{\mathrm{out},s}
&=\zeta_{\kk\mu}\hat{d}_{\kk\mu},\\
\hat{L}_{\kk\mu}^{\mathrm{in},s}
&=\bar\zeta_{\kk\mu}^{*}
\hat{d}^\dagger_{\kk\mu}.
\end{align}
\end{subequations}
Here ``out'' and ``in'' denote electron removal and
injection, respectively; $s$ labels static band-diagonal channels.
The relative phases of the coherent gain and loss jumps
in Eqs.~\eqref{eq:jumpsout} and \eqref{eq:jumpsin}
are deliberately opposite, as required to obtain an
analytic solution. A constant phase in an individual
jump is physically irrelevant, but the relative phase
between its two band components is not.

The $\zeta,\bar\zeta$ channels allow each band to exchange
electrons with an independent, incoherent reservoir.
By contrast, the $\eta,\bar\eta$ channels represent common
reservoirs that remove or inject coherent superpositions
of band states. The latter require a phase reference and
special reservoir engineering.
The Keldysh-Lindblad formulation is not restricted to
the specific jump operators in Eqs.~\eqref{eq:jumps} and can
accommodate general time-periodic dissipators~\cite{Stefanucci2024,ZhangPRX2026}.
The particular choice made here allows us to obtain
an exact analytical solution.

To simplify the notation, we suppress $\kk$ unless needed.
We describe the one-particle dynamics using Green's
functions on the Keldysh contour
$\mathcal C=\mathcal C_-\cup\mathcal C_+$, where
$\mathcal C_-$ and $\mathcal C_+$ denote the forward
and backward branches, respectively. Writing
$z=t_\pm$ for a time on either branch, the
contour-ordered Green's function is defined as $G_{\mu\nu}(z,z')
=-i\big\langle
\mathcal T\big\{
\hat d_\mu(z)\hat d_\nu^\dagger(z')\big\}
\big\rangle$,
where $\mathcal T$ denotes contour ordering
and the expectation value is evaluated using the
dissipative contour formulation
of Ref.~\cite{Stefanucci2024}.
The lesser and greater components are $G^{\lessgtr}_{\mu\nu}(t,t')
\equiv G_{\mu\nu}(t_\mp,t'_\pm)$.
The retarded and advanced components are $G^R_{\mu\nu}(t,t')\equiv \theta(t-t')
\big[G^>_{\mu\nu}(t,t')
-G^<_{\mu\nu}(t,t')\big]$ and $G^A_{\mu\nu}(t,t')\equiv -\theta(t'-t)
\big[G^>_{\mu\nu}(t,t')
-G^<_{\mu\nu}(t,t')\big]=\big[G^R_{\nu\mu}(t',t)\big]^*$, respectively. The one-particle density matrix is obtained from the
equal-time lesser Green's function, $\rho_{\mu\nu}(t)=-iG^<_{\mu\nu}(t,t)$. The matrix $\rho$
should be distinguished from the many-body
density operator $\hat\varrho$.

For the quadratic Lindblad dynamics considered in Eq.~\eqref{eq:lindblad},
the equations of motion for $G^R$, $G^<$ and $\rho$ close
exactly \cite{Stefanucci2024}:
\begin{subequations}\label{eq:kinetic}
\begin{align}
&[i\partial_t-h(t)]G^R(t,t')
=\delta(t-t')\I,\\
&[i\partial_t-h(t)]G^<(t,t')
=2i V^{\rm in}(t)G^A(t,t'),\\
&G^<(t,t')[-i\overleftarrow{\partial}_{t'}-h^\dagger(t')]
=2i G^R(t,t')V^{\rm in}(t'),\\
&\partial_t\rho(t)
=-ih(t)\rho(t)+i\rho(t)h^\dagger(t)
+2V^{\mathrm{in}}(t).
\end{align}
\end{subequations}
The non-Hermitian one-particle generator can be decomposed
into a coherent and a dissipative part,
\begin{subequations}\label{eq:labmat}
\begin{align}
h(t)&=h_{\mathrm{coh}}(t)-i\Gamma(t),\label{eq:hlab}\\
\Gamma(t)&=V^{\mathrm{out}}(t)+V^{\mathrm{in}}(t),
\end{align}
\end{subequations}
where $h_{\mathrm{coh}}(t)$ is the Hermitian coherent
single-particle Hamiltonian,
\begin{align}
h_{\mathrm{coh}}(t)=
\begin{pmatrix}
\epsilon_v&P^*e^{i\Om t}\\
Pe^{-i\Om t}&\epsilon_c
\end{pmatrix}.
\end{align}
The matrices $V^{\mathrm{in}}$ and $V^{\mathrm{out}}$
describe electron injection and removal, respectively,
\begin{align}
V^{\mathrm{in}}(t)&=
\begin{pmatrix}
\bar V_v&\bar{U}^*e^{i\Om t}\\
\bar{U}e^{-i\Om t}&\bar V_c
\end{pmatrix},\\
V^{\mathrm{out}}(t)&=
\begin{pmatrix}
V_v&U^* e^{i\Om t}\\
U e^{-i\Om t}&V_c
\end{pmatrix}.
\label{eq:Vout}
\end{align}
The parameters entering these matrices are
\begin{subequations}\label{eq:parameters}
\begin{align}
\bar V_\mu&=|\bar\eta_\mu|^2+|\bar\zeta_\mu|^2,\quad  V_\mu=|\eta_\mu|^2+|\zeta_\mu|^2,\\
\bar U&=\bar\eta_c^*\bar\eta_v,\quad U=\eta_c^*\eta_v.
\end{align}
\end{subequations}
Both $V^{\mathrm{in}}$ and $V^{\mathrm{out}}$ are
Hermitian positive semidefinite. Hence,
$0\preceq V^{\mathrm{in}}\preceq\Gamma$,
as follows directly from the Lindblad construction.

Consequently, the total broadening matrix and the
non-Hermitian generator take the explicit forms
\begin{align}
\Gamma(t)&=
\begin{pmatrix}
\gamma_v&C^*e^{i\Om t}\\
Ce^{-i\Om t}&\gamma_c
\end{pmatrix},\\
h(t)&=
\begin{pmatrix}
\epsilon_v-i\gamma_v&F_+e^{i\Om t}\\
F_-e^{-i\Om t}&\epsilon_c-i\gamma_c
\end{pmatrix},
\end{align}
where
\begin{subequations}\label{eq:parameters1}
\begin{align}
\gamma_\mu
&=V_\mu+\bar V_\mu,\\
C&=U+\bar{U},\\
F_+&=P^*-iC^*,\qquad F_-=P-iC.
\end{align}
\end{subequations}

\section{Exact Green's functions and exceptional point}\label{sec:solution}

% \subsection{Stationary rotating frame}

We eliminate the explicit time dependence by introducing
the unitary transformation
\begin{align}\label{eq:R}
R(t)=
\begin{pmatrix}
e^{i\Om t/2}&0\\
0&e^{-i\Om t/2}
\end{pmatrix}.
\end{align}
We define the rotating-frame Green's functions and
density matrix through
\begin{align}
G^\alpha(t,t')
&=R(t)g^\alpha(t,t')R^\dagger(t'),
\qquad \alpha=R,A,<,>,\nonumber\\
\rho(t)&=R(t)n(t)R^\dagger(t).
\end{align}
The transformed generator and injection matrix
are time independent:
\begin{subequations}\label{eq:rotmat}
\begin{align}
\mathsf h
&=R^\dagger hR-iR^\dagger\dot R
=\begin{pmatrix}
a&F_+\\
F_-&b
\end{pmatrix},
\label{eq:hrot}\\
a&=\epsilon_v+\frac{\Om}{2}-i\gamma_v,\qquad
b=\epsilon_c-\frac{\Om}{2}-i\gamma_c,\\
\mathsf V^{\mathrm{in}}
&=R^\dagger V^{\mathrm{in}}R
=\begin{pmatrix}
\bar V_v&\bar U^*\\
\bar U&\bar V_c
\end{pmatrix}.
\label{eq:Vrot}
\end{align}
\end{subequations}
Accordingly, Eqs.~\eqref{eq:kinetic} become
\begin{subequations}\label{eq:kinetic1}
\begin{align}
&[i\partial_t-\mathsf h]g^R(t,t')
=\delta(t-t')\I,\\
&[i\partial_t-\mathsf h]g^<(t,t')
=2i\mathsf V^{\mathrm{in}}g^A(t,t'),\\
&g^<(t,t')
[-i\overleftarrow{\partial}_{t'}-\mathsf h^\dagger]=2ig^R(t,t')\mathsf V^{\mathrm{in}},\\
&\partial_t n(t)
=-i\mathsf h n(t)+in(t)\mathsf h^\dagger
+2\mathsf V^{\mathrm{in}}.
\end{align}
\end{subequations}
The removal matrix transforms similarly,
$\mathsf V^{\mathrm{out}}
=R^\dagger V^{\mathrm{out}}R$.
Thus $\mathsf h=\mathsf h_{\mathrm{coh}}-i\mathsf\Gamma$,
where
$\mathsf\Gamma
=\mathsf V^{\mathrm{out}}+\mathsf V^{\mathrm{in}}$
is the total broadening matrix in the rotating frame.

We focus on the long-time stationary solution,
for which $g^\alpha(t,t')=g^\alpha(t-t')$
and $n(t)=n$.
The density matrix is then
$\rho(t)=R(t)nR^\dagger(t)$.
Since $R(t+T)=-R(t)$ for $T=2\pi/\Om$,
the density matrix and the two-time Green's
functions are periodic under
$t\to t+T$ and $t'\to t'+T$,
despite the antiperiodicity of $R(t)$.

% \subsection{Exact Green's functions, spectra, and steady-state occupations}
% \label{sec:occupations}

In the stationary rotating frame, the retarded
Green's function is
\begin{align}\label{eq:gR}
g^R(\om)
&=\big[(\om+i0^+)\I-\mathsf h\big]^{-1}
\nonumber\\
&=\frac{1}{D(\om)}
\begin{pmatrix}
\om-b&F_+\\
F_-&\om-a
\end{pmatrix},
\end{align}
where
\begin{align}\label{eq:D}
D(\om)
&=\det[\om\I-\mathsf h]\nonumber\\
&=(\om-a)(\om-b)-F_+F_-.
\end{align}
Thus, the zeros of $D(\om)$ are the eigenvalues
of $\mathsf h$, corresponding to the complex
poles of the retarded Green's function.

The advanced Green's function is
$g^A(\om)=[g^R(\om)]^\dagger$
for real $\om$.
The lesser Green's function follows exactly from
the Keldysh equations,
\begin{align}\label{eq:lesserexact}
g^<(\om)
&=2i\,g^R(\om)\mathsf V^{\mathrm{in}}g^A(\om)
\nonumber\\
&=\frac{2i}{|D(\om)|^2}
\begin{pmatrix}
\om-b&F_+\\
F_-&\om-a
\end{pmatrix}
\mathsf V^{\mathrm{in}}
\begin{pmatrix}
\om-b^*&F_-^*\\
F_+^*&\om-a^*
\end{pmatrix}.
\end{align}
These expressions are valid irrespective of whether
$\mathsf h$ is diagonalizable.

We define the total and occupied spectral matrices
in the rotating frame as
\begin{subequations}\label{eq:defAs}
\begin{align}
\mathsf A(\om)
&=i[g^R(\om)-g^A(\om)]
=2g^R(\om)\mathsf\Gamma g^A(\om),\label{defAr}\\
\mathsf A^<(\om)
&=-ig^<(\om)
=2g^R(\om)\mathsf V^{\mathrm{in}}g^A(\om).
\end{align}
\end{subequations}
The diagonal components of the total spectral
matrix are
\begin{subequations}\label{eq:generalA}
\begin{align}
\mathsf A_{vv}(\om)
&=-2\,\mathrm{Im}
\frac{\om-b}{D(\om)},\\
\mathsf A_{cc}(\om)
&=-2\,\mathrm{Im}
\frac{\om-a}{D(\om)}.
\end{align}
\end{subequations}
The corresponding occupied parts are
\begin{subequations}\label{eq:generalAless}
\begin{align}
\mathsf A^<_{vv}(\om)
=\frac{2}{|D(\om)|^2}\Big[
&\bar V_v|\om-b|^2+\bar V_c|F_+|^2
\nonumber\\
&+2\mathrm{Re}\big[(\om-b)F_+^*\bar U^*\big]
\Big],\\
\mathsf A^<_{cc}(\om)
=\frac{2}{|D(\om)|^2}\Big[
&\bar V_v|F_-|^2+\bar V_c|\om-a|^2
\nonumber\\
&+2\mathrm{Re}\big[F_-(\om-a)^*\bar U^*\big]
\Big].
\end{align}
\end{subequations}
The interference terms arise from coherent
reservoir injection and vanish when $\bar U=0$.
Since $0\preceq\mathsf V^{\mathrm{in}}
\preceq\mathsf\Gamma$, the spectral matrices
satisfy
\begin{align}\label{eq:bounds}
0\preceq\mathsf A^<(\om)
\preceq\mathsf A(\om).
\end{align}

The diagonal Green's functions
depend only on the relative time.
Their band-resolved total and occupied spectra
are obtained by shifting the rotating-frame
frequency:
\begin{subequations}\label{eq:labG}
\begin{align}
A_v(\om)
&=\mathsf A_{vv}(\om+\Om/2),&
A_v^<(\om)
&=\mathsf A^<_{vv}(\om+\Om/2),\\
A_c(\om)
&=\mathsf A_{cc}(\om-\Om/2),&
A_c^<(\om)
&=\mathsf A^<_{cc}(\om-\Om/2).
\end{align}
\end{subequations}
Thus $0\le A_\mu^<(\om)\le A_\mu(\om)$
for both bands.

A simple picture based on the complex poles suggests
that the spectra $\mathsf A_{vv}^{<}(\om)$ and $\mathsf A_{cc}^{<}(\om)$ in
Eq.~\eqref{eq:generalAless} should generally exhibit two peaks,
associated with the two distinct zeros of $D(\omega)$.
At an EP, where the two poles coalesce, one would
instead expect a single peak in each spectrum,
located at the same energy in the rotating frame.
According to Eq.~\eqref{eq:labG}, this would correspond to
one peak in $A_v^{<}(\om)$ and one in $A_c^{<}(\om)$,
separated by the driving frequency $\Omega$.
As we shall demonstrate below, however, this
intuitive correspondence between complex poles
and real-frequency spectral maxima does not
always hold.

The stationary one-particle density matrix
$n$ satisfies the Lyapunov equation
\begin{align}\label{eq:lyapunov}
0=-i\mathsf h n+in\mathsf h^\dagger
+2\mathsf V^{\mathrm{in}}.
\end{align}
If all eigenvalues of $\mathsf h$ have strictly
negative imaginary parts, the stationary solution
is unique and can be written as
\begin{align}\label{eq:intn}
n
&=\int\frac{\dd\om}{2\pi}\mathsf A^<(\om)
\nonumber\\
&=2\int_0^\infty\dd s\,
e^{-i\mathsf h s}\mathsf V^{\mathrm{in}}
e^{i\mathsf h^\dagger s}.
\end{align}
This representation remains valid at exceptional
points, where $\mathsf h$ may be defective.

For the two-band system, we write
\begin{align}\label{eq:nmatrix}
n=
\begin{pmatrix}
f_v&p^*\\
p&f_c
\end{pmatrix}.
\end{align}
The stationary interband polarization is
\begin{align}\label{eq:p}
p=\frac{F_+^*f_c-F_-f_v-2i\bar U}{b-a^*}.
\end{align}
Substituting this expression into the diagonal
components of Eq.~\eqref{eq:lyapunov} gives
an explicit solution for the occupations.
We obtain
\begin{align}\label{eq:pop}
\begin{pmatrix}
f_v\\ f_c
\end{pmatrix}
=&
\begin{pmatrix}
\displaystyle
\gamma_v+\mathrm{Im}\frac{F_+F_-}{b-a^*}
&
\displaystyle
-|F_+|^2\mathrm{Im}\frac{1}{b-a^*}
\\[8pt]
\displaystyle
-|F_-|^2\mathrm{Im}\frac{1}{b-a^*}
&
\displaystyle
\gamma_c-\mathrm{Im}\frac{F_+F_-}{b^*-a}
\end{pmatrix}^{-1}
\nonumber\\
&\times
\begin{pmatrix}
\displaystyle
\bar V_v-2\mathrm{Re}\frac{F_+\bar U}{b-a^*}
\\[8pt]
\displaystyle
\bar V_c+2\mathrm{Re}\frac{F_-\bar U^*}{b^*-a}
\end{pmatrix}.
\end{align}
Equations~\eqref{eq:p} and \eqref{eq:pop}
completely determine the stationary density
matrix for arbitrary coherent and incoherent
reservoir couplings.

Finally, the positivity of the injection and
removal matrices, together with the stability
of $\mathsf h$, guarantees
\begin{align}\label{eq:nbound}
0\preceq n\preceq\I.
\end{align}
Hence the natural-orbital occupations lie
between zero and one, as required by
fermionic statistics. This bound remains
valid at exceptional points.

The zeros of $D(\om)=\det[\om\I-\mathsf h]$,
and hence the poles of the retarded Green's
function, are the eigenvalues of the
rotating-frame generator $\mathsf h$:
\begin{align}\label{eq:eigen}
\lambda_\pm=\frac{a+b\pm\mathcal S}{2},\qquad
\mathcal S=\sqrt{(b-a)^2+4F_+F_-}.
\end{align}
In an extended Floquet representation, these
eigenvalues have equivalent copies shifted by
integer multiples of $\Om$. The different energy
shifts of the valence and conduction spectra
in Eq.~\eqref{eq:labG} are fixed by the
rotating-frame transformation.

The eigenvalues become degenerate when
\begin{align}\label{eq:ep}
\mathcal S^2=(b-a)^2+4F_+F_-=0.
\end{align}
However, eigenvalue degeneracy alone does not
guarantee an EP, since the corresponding
eigenvectors must also coalesce. To establish
this, we introduce the traceless part of
$\mathsf h$,
\begin{align}
\mathsf N
&=\mathsf h-\lambda_{\rm EP}\I\nonumber\\
&=
\begin{pmatrix}
(a-b)/2&F_+\\
F_-&(b-a)/2
\end{pmatrix},
\qquad
\lambda_{\rm EP}=\frac{a+b}{2}.
\end{align}
At the degeneracy, $\mathsf N$ satisfies
\begin{align}
\mathsf N^2=\frac{\mathcal S^2}{4}\I=0.
\end{align}
Provided that $\mathsf N\neq0$, it is a
nonzero nilpotent matrix of rank one.
Consequently, its null space is one-dimensional,
meaning that $\mathsf h$ has only one linearly
independent eigenvector at the degeneracy.
The two eigenvectors therefore coalesce,
confirming a second-order EP.

The retarded Green's function at the EP
then takes the form
\begin{align}\label{eq:secondpole}
g^R(\om)
&=\left[(\om-\lambda_{\rm EP})\I-\mathsf N\right]^{-1}
\nonumber\\
&=\frac{\I}{\om-\lambda_{\rm EP}}
+\frac{\mathsf N}{(\om-\lambda_{\rm EP})^2},
\end{align}
where we have used $\mathsf N^2=0$.
This is the resolvent of a defective, rather
than merely degenerate, non-Hermitian matrix.

To understand how the spectral function behaves
as the EP is approached, we consider the
biorthogonal spectral projectors away from
the degeneracy:
\begin{align}\label{eq:projectors}
\mathsf P_\pm
&=\frac{\mathsf h-\lambda_\mp\I}
{\lambda_\pm-\lambda_\mp}
=\frac{\I}{2}
\pm\frac{\mathsf N}{\mathcal S},
\\
g^R(\om)
&=\sum_{\nu=\pm}
\frac{\mathsf P_\nu}{\om-\lambda_\nu}.
\end{align}
From Eq.~\eqref{defAr}, the corresponding
mode-resolved contributions to the spectral
matrix are
\begin{align}
\mathsf A_\nu(\om)
=i\left[
\frac{\mathsf P_\nu}{\om-\lambda_\nu}
-\frac{\mathsf P_\nu^\dagger}
{\om-\lambda_\nu^*}
\right],
\end{align}
so that
$\mathsf A(\om)=\sum_{\nu=\pm}\mathsf A_\nu(\om)$.

As the EP is approached, $\mathcal S\to0$,
while $\mathsf N$ remains nonzero.
Consequently, the individual projectors contain
terms proportional to $1/\mathcal S$ and become
singular. The corresponding mode-resolved
spectral contributions therefore exhibit
nonanalytic behavior as the eigenvalues
coalesce. However, these singular contributions
cancel when the two modes are summed, leaving
the full spectral matrix finite at the EP,
as explicitly shown by Eq.~\eqref{eq:secondpole}.
Thus, the nonanalytic behavior of individual
eigenmodes does not necessarily survive in the
full spectral function.

A related cancellation of nonanalytic
eigenstate-resolved contributions in the full
spectral function was identified by
Talkington and Claassen for quadratic
Lindbladians, where it was attributed to
contour-reversal symmetry
\cite{TalkingtonClaassen2024}.

\section{Static band-diagonal gain and loss}
\label{sec:independent}

From Eq.~\eqref{eq:defAs}, we observe that the total
spectral function $\mathsf A$ depends on the reservoirs
only through the total broadening matrix
$\mathsf\Gamma=\mathsf V^{\mathrm{in}}+\mathsf V^{\mathrm{out}}$,
whereas the occupied spectral function $\mathsf A^<$
depends explicitly on the injection matrix
$\mathsf V^{\mathrm{in}}$.
This distinction allows us to vary the relative
strengths of injection and removal while keeping
$\mathsf\Gamma$ fixed.
Such a redistribution leaves the non-Hermitian
generator $\mathsf h$, its EPs,
and the entire total spectral function unchanged,
while modifying the occupied spectral lineshape.
We use this freedom to investigate how reservoir-
controlled electronic populations affect the
number and shape of occupied spectral peaks
at a fixed EP.

To investigate this possibility in the simplest setting,
we switch off the phase-coherent dissipative channels
and retain only static, band-diagonal injection and
removal processes. We therefore set
\begin{align}\label{eq:diagcase}
\eta_v=\eta_c=\bar\eta_v=\bar\eta_c=0,
\qquad U=\bar U=C=0.
\end{align}
The injection and total broadening matrices then become
\begin{align}
\mathsf V^{\mathrm{in}}
=\mathrm{diag}(\bar V_v,\bar V_c),\qquad
\mathsf\Gamma=\mathrm{diag}(\gamma_v,\gamma_c),
\end{align}
where
\begin{align}
\bar V_\mu=|\bar\zeta_\mu|^2,\qquad
\gamma_\mu=|\zeta_\mu|^2+|\bar\zeta_\mu|^2.
\end{align}
With $F_+=P^*$ and $F_-=P$, the eigenvalues of
$\mathsf h$ coalesce at an exceptional point when
\begin{align}\label{eq:threshold}
\epsilon_c-\epsilon_v=\Om,\qquad
2|P|=|\gamma_c-\gamma_v|.
\end{align}

We introduce two reservoir configurations, A and B,
and continuously interpolate between them using
$0\le s\le1$:
\begin{subequations}\label{eq:ratepartition}
\begin{align}
|\bar\zeta_\mu(s)|^2
&=(1-s)\bar V_\mu^A+s\bar V_\mu^B,\\
|\zeta_\mu(s)|^2
&=(1-s)V_\mu^A
+sV_\mu^B.
\end{align}
\end{subequations}
Here $0\le \bar V_\mu^{A,B}\le\gamma_\mu$,
and the corresponding removal rates are
$V_\mu^{A,B}=\gamma_\mu-\bar V_\mu^{A,B}$.
$s=0$ and $s=1$ correspond to configurations
A and B, respectively.
By construction,
$|\zeta_\mu(s)|^2+|\bar\zeta_\mu(s)|^2
=\gamma_\mu$ for every $s$.
Thus, $\mathsf h$, $g^R$, and the total spectral
function are independent of $s$, while $g^<$
and the occupied spectra vary with the injection
rates $\bar V_\mu(s)=|\bar\zeta_\mu(s)|^2$.

The occupied spectra are
\begin{subequations}\label{eq:diagonalA}
\begin{align}
A_v^<(\om;s)
&=\frac{2\big[
\bar V_v(s)|\om-\epsilon_c+\Om+i\gamma_c|^2
+\bar V_c(s)|P|^2\big]}
{|D(\om+\Om/2)|^2},\\
A_c^<(\om;s)
&=\frac{2\big[
\bar V_c(s)|\om-\epsilon_v-\Om+i\gamma_v|^2
+\bar V_v(s)|P|^2\big]}
{|D(\om-\Om/2)|^2}.
\end{align}
\end{subequations}
The total spectra $A_\mu(\om)$ follow from the
same expressions upon replacing $\bar V_\mu(s)$
by $\gamma_\mu$.

The interpolation above ensures that
the retarded spectrum remains unchanged for
all $s$. We now impose an additional condition
on the two endpoint configurations, choosing
their injection and removal rates to be
complementary:
\begin{align}\label{eq:complementrates}
\bar V_\mu^B=\gamma_\mu-\bar V_\mu^A.
\end{align}
With this choice, the injection matrix of B
coincides with the removal matrix of A, and
vice versa. This leads to the exact relations
\begin{subequations}\label{eq:complement}
\begin{align}
\mathsf A_B^<(\om)
&=\mathsf A(\om)-\mathsf A_A^<(\om),\\
n_A+n_B&=\I.
\end{align}
\end{subequations}
These relations hold at every momentum.
In particular, $n_A+n_B=\I$ implies
$\Tr n_A+\Tr n_B=2$.
In Sec.~\ref{sec:material}, we further choose
the reservoir rates such that
$\Tr n_A=\Tr n_B=1$ at the resonance momenta.

Along the interpolation, the occupied spectral
function and stationary density matrix satisfy
\begin{subequations}\label{eq:interpolation}
\begin{align}
\mathsf A^<(\om;s)
&=(1-s)\mathsf A_A^<(\om)
+s\mathsf A_B^<(\om),\\
n(s)&=(1-s)n_A+sn_B.
\end{align}
\end{subequations}
In particular, at the midpoint $s=1/2$,
the occupied spectral function is exactly
half of the total spectral function,
$\mathsf A^<(\om;1/2)=\mathsf A(\om)/2$,
and the density matrix satisfies
$n(1/2)=\I/2$ at every momentum.
This provides a reference configuration
with uniform half occupation, allowing us
to examine how changes in the electronic
populations affect the occupied spectral
lineshape while leaving the retarded
spectrum unchanged.

\section{Black phosphorus}
\label{sec:material}

Floquet band hybridization has been
observed by ARPES in several quantum
materials~\cite{Wang2013,Mahmood2016,
Boschini2024}.
In particular, near-resonant Floquet
band hybridization has been observed
in black phosphorus using pump photon
energies of $340$--$440$ meV.
The observed band renormalization depends
strongly on pump polarization, with
pronounced hybridization for electric
fields aligned along the armchair
direction~\cite{ZhouNature2023,ZhouPRL2023}.
Motivated by these observations, we
consider a minimal two-band model along
the armchair direction
\cite{Qiao2014,Rudenko2014,Liu2014},

\begin{subequations}\label{eq:bp}
\begin{align}
\epsilon_v(k)&=-E_g/2-\alpha_vk^2,\\
\epsilon_c(k)&=E_g/2+\alpha_ck^2,\\
P(k)&=P_0,
\end{align}
\end{subequations}
where $k$ is measured from the band extremum
and the pump is armchair polarized.
In the following momentum-resolved calculations,
we assume momentum-independent decay rates,
i.e., $\gamma_\mu(k)=\gamma_\mu$.
Thus, the momentum dependence of the
non-Hermitian generator enters only through
the bare band dispersions.
We choose the parameters
\begin{align}\label{eq:bpvalues}
&E_g=0.375~\mathrm{eV},\quad
\Om=0.400~\mathrm{eV},\nonumber\\
&\alpha_v=20~\mathrm{eV}\,\text{\AA}^2,\quad
\alpha_c=25~\mathrm{eV}\,\text{\AA}^2,\nonumber\\
&\gamma_v=20~\mathrm{meV},\quad
\gamma_c=80~\mathrm{meV}.
\end{align}
The band curvature parameters correspond to
effective masses $m_h^*\simeq 0.19m_0$ and
$m_e^*\simeq 0.15m_0$ along the armchair direction,
consistent with reported theoretical and experimental
values for few-layer black phosphorus~\cite{Yuan2015,Margot2023,Cakir2015}.

The resonance condition
$\epsilon_c(k)-\epsilon_v(k)=\Om$
is fulfilled at two momenta,
\begin{align}\label{eq:kstar}
k=\pm k_\star,\qquad
k_\star=
\sqrt{\frac{\Om-E_g}{\alpha_v+\alpha_c}}
\simeq0.0236~\text{\AA}^{-1}.
\end{align}
With $|P_0|=30$ meV, the EP condition
in Eq.~\eqref{eq:threshold} is satisfied
at both momenta. These are genuine second-order
EPs, while the generator is diagonalizable
away from resonance.

We first examine how reservoir engineering
affects the energy distribution curves (EDCs)
at a fixed EP. As discussed in
Sec.~\ref{sec:independent}, the total broadening
$\gamma_\mu$ determines the retarded generator,
whereas the injection rates $\bar V_\mu$ can be
varied independently without modifying
the retarded spectra or the EP positions.
We use the complementary configurations
A and B and their interpolation defined
in Eqs.~\eqref{eq:ratepartition}
and \eqref{eq:complement}.

To isolate spectral redistribution from changes
in the total electron population, we impose
the fixed-filling condition $\Tr n_A=1$
at the exceptional momentum $k=k_\star$.
Substituting the stationary occupations from
Eq.~\eqref{eq:pop}, this condition becomes
\begin{align}\label{eq:fixed_filling}
&(\gamma_c+2J)\bar V_v^A
+(\gamma_v+2J)\bar V_c^A
\nonumber\\
&\hspace{2em}=
\gamma_v\gamma_c+J(\gamma_v+\gamma_c),
\qquad
J=\frac{|P_0|^2}{\gamma_v+\gamma_c}.
\end{align}
For the parameters above, $J=9$ meV.
Choosing $\bar V_v^A=19$ meV and imposing
Eq.~\eqref{eq:fixed_filling}, together
with the complementary relation
$\bar V_\mu^B=\gamma_\mu-\bar V_\mu^A$, gives
\begin{subequations}\label{eq:rate_pairs}
\begin{align}
(\bar V_v^A,\bar V_c^A)&=(19,16.79)~\mathrm{meV},\\
(\bar V_v^B,\bar V_c^B)&=(1,63.21)~\mathrm{meV}.
\end{align}
\end{subequations}
Both configurations satisfy
$0\le \bar V_\mu^{A,B}\le\gamma_\mu$.
Their stationary band occupations at the EP are
\begin{subequations}\label{eq:pop_pairs}
\begin{align}
(f_v^A,f_c^A)&=(0.74,0.26),\\
(f_v^B,f_c^B)&=(0.26,0.74).
\end{align}
\end{subequations}
Thus the two reference environments have
opposite population imbalances but the same
total occupation. By linearity, the interpolation
preserves
\begin{align}\label{eq:fixed_trace_s}
\Tr n(\pm k_\star;s)=1,\qquad 0\le s\le1.
\end{align}

The same condition holds at both resonance
momenta because the dispersions are even
in $k$ and the reservoir rates are
momentum independent.

It is important to distinguish this
fixed-filling condition from the complementary
identities of Eq.~\eqref{eq:complement}.
The latter hold at every momentum, whereas
$\Tr n_A=\Tr n_B=1$ was imposed only at
resonance. Away from $\pm k_\star$, the
total electron occupation generally depends
on momentum and may vary with the reservoir
configuration. The interpolation midpoint
$s=1/2$ is a special case, for which
$n(k;1/2)=\I/2$ at every momentum.

\begin{figure*}[t]
\centering
\includegraphics[width=0.98\textwidth]
{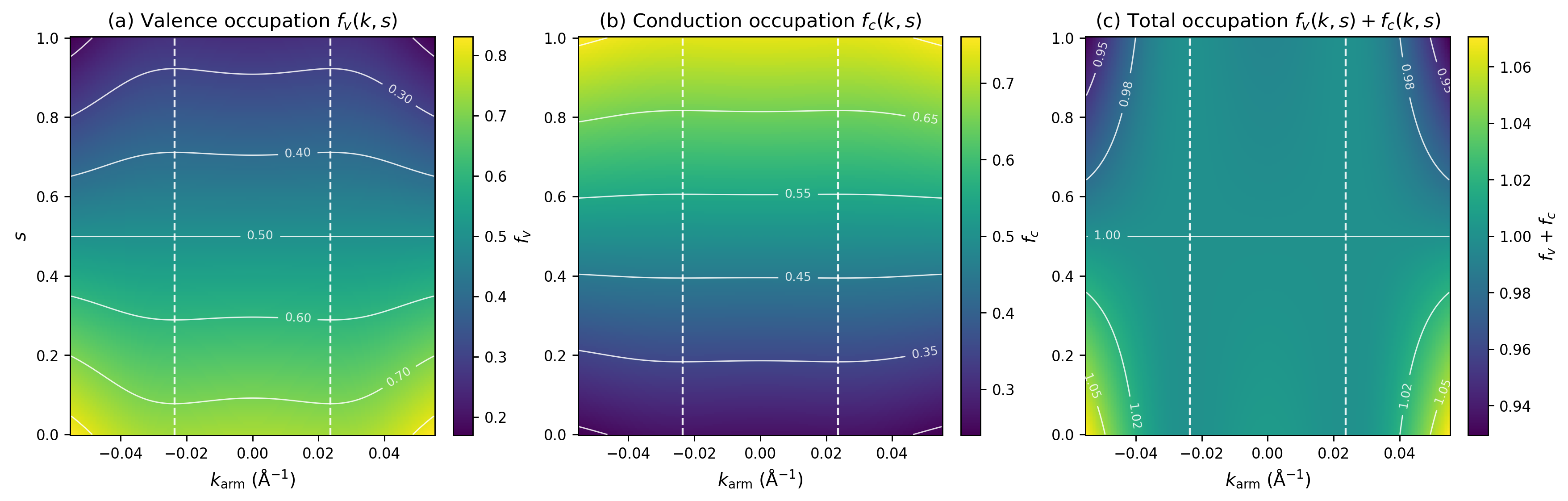}
\caption{
Momentum- and reservoir-dependent stationary
band occupations.
(a) Valence-band occupation $f_v(k;s)$.
(b) Conduction-band occupation $f_c(k;s)$.
(c) Total occupation
$f_v(k;s)+f_c(k;s)=\Tr n(k;s)$.
The interpolation parameter $s$ varies
from configuration A ($s=0$) to
configuration B ($s=1$).
White contour lines indicate constant
occupation values, while vertical dashed
lines mark the EP momenta $k=\pm k_\star$.
The total occupation is unity at both EPs
for all $s$, and at $s=1/2$ for every momentum.
}
\label{fig:populations}
\end{figure*}

Figure~\ref{fig:populations} shows the
momentum dependence of the stationary
band occupations $f_v(k;s)$ and $f_c(k;s)$,
together with their sum.
As $s$ increases from configuration A to B,
electrons are redistributed from the valence
to the conduction band, as shown in
Figs.~\ref{fig:populations}(a,b).
The total occupation in
Fig.~\ref{fig:populations}(c) remains
exactly unity at $k=\pm k_\star$ for all $s$, i.e., $f_v(\pm k_\star;s)+f_c(\pm k_\star;s)=1$.
Away from these momenta, it exhibits a
modest variation with $s$, while remaining
unity at $s=1/2$ throughout the momentum
range. Thus, the reservoir interpolation
primarily redistributes electrons between
the two bands, although the total occupation $f_v( k;s)+f_c(k;s)$
is not strictly conserved at every momentum.

\begin{figure*}[t]
\centering
\includegraphics[width=0.98\textwidth]
{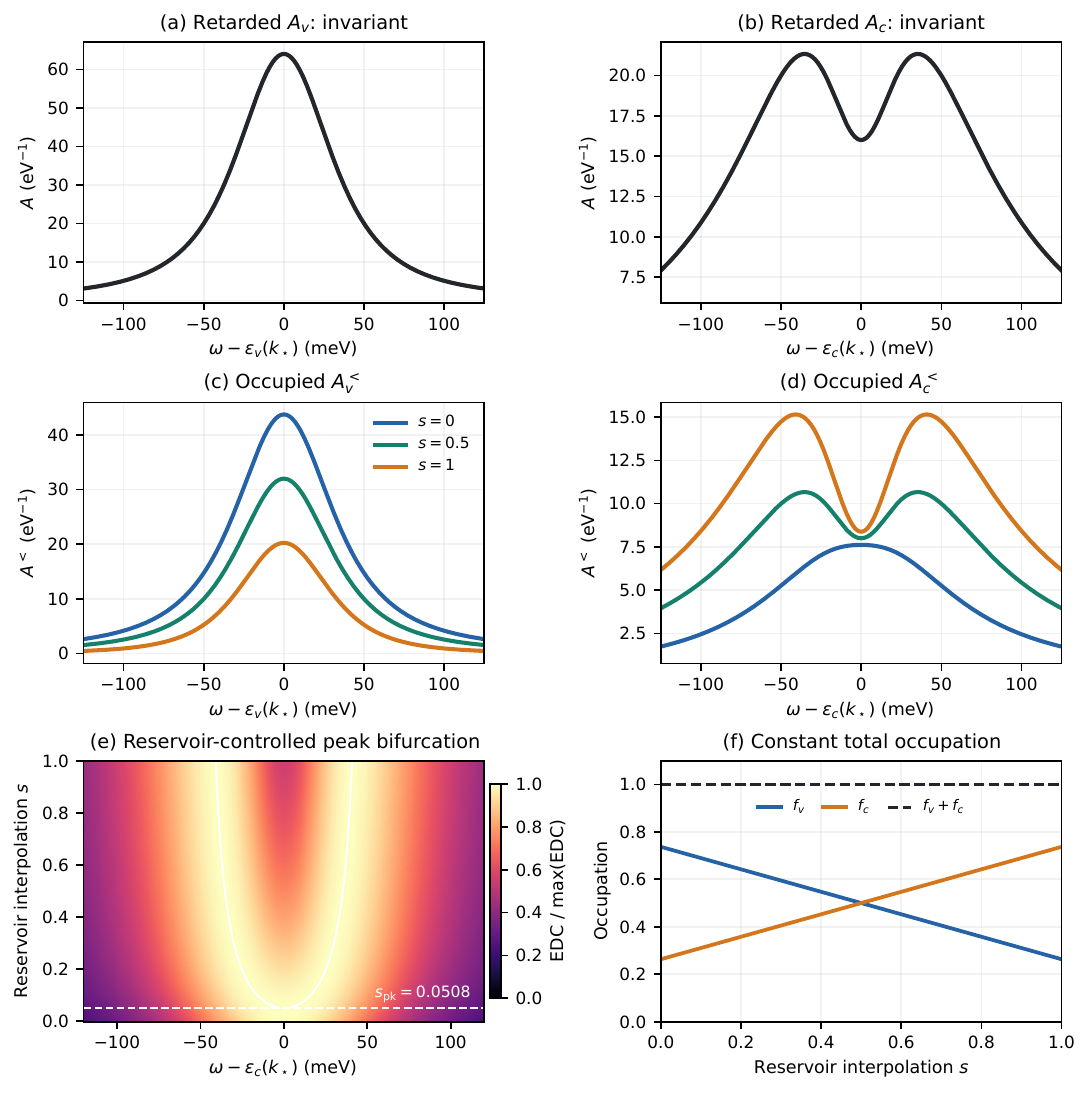}
\caption{
Reservoir control at the fixed EP $k=k_\star$.
(a,b) Total valence and conduction EDCs,
which are independent of the reservoir
interpolation.
(c,d) Occupied EDCs at $s=0$, $1/2$, and $1$,
showing the redistribution of spectral weight.
(e) Evolution of the occupied conduction EDC,
with each frequency slice normalized to its
maximum. White curves show the peak positions
from Eq.~\eqref{eq:split_positions}, and the
dashed horizontal line marks
$s_{\rm pk}=0.05083$.
(f) Band populations along the interpolation,
with $f_v+f_c=1$.
}
\label{fig:reservoir}
\end{figure*}

We now examine how this redistribution of
electronic populations affects the spectral
lineshapes at a fixed EP.
Figure~\ref{fig:reservoir}(a,b) shows the
total valence and conduction EDCs at
$k=k_\star$.
The total valence spectrum has a single
maximum, whereas the total conduction
spectrum has two.
Both remain unchanged with $s$, since
the retarded Green's function and its
complex poles are fixed.
As shown in Fig.~\ref{fig:reservoir}(c,d),
the occupied valence EDC also remains
single-peaked.
In contrast, the occupied conduction EDC
evolves from a single central maximum in
configuration A to two separated maxima
in configuration B.
This change occurs at the same EP and
without changing the total electron
occupation at $k=\pm k_\star$, i.e., $f_v(\pm k_\star;s)+f_c(\pm k_\star;s)=1$,
as illustrated
in Fig.~\ref{fig:reservoir}(f).

The onset of this occupied peak splitting
can be determined analytically.
At the EP, the conduction occupied spectrum
reduces to
\begin{align}\label{eq:lesser_peak_switch}
A_c^<(\om;s)
=
\frac{
2\big[
\bar V_c(s)((\om-\epsilon_c)^2+\gamma_v^2)
+\bar V_v(s)|P_0|^2
\big]
}{
\big[
(\om-\epsilon_c)^2
+(\gamma_v+\gamma_c)^2/4
\big]^2
},
\end{align}
where $\epsilon_c=\epsilon_c(k_\star)$.
Two distinct off-center maxima occur if
\begin{align}\label{eq:two_maxima}
\bar V_c(s)\left[
\frac{(\gamma_v+\gamma_c)^2}{4}
-2\gamma_v^2
\right]
>2\bar V_v(s)|P_0|^2.
\end{align}
For the chosen parameters, this becomes
$\bar V_c(s)/\bar V_v(s)>18/17$.
Using the interpolation of
Eq.~\eqref{eq:ratepartition} with the
endpoints in Eq.~\eqref{eq:rate_pairs},
the threshold is $s_{\rm pk}\simeq0.05083$.
Above this threshold, the two maxima
are located at
\begin{align}\label{eq:split_positions}
\om_\pm(s)-\epsilon_c
=\pm\sqrt{
\frac{(\gamma_v+\gamma_c)^2}{4}
-2\gamma_v^2
-\frac{2\bar V_v(s)|P_0|^2}{\bar V_c(s)}
}.
\end{align}
Figure~\ref{fig:reservoir}(e) shows the
continuous evolution of the occupied
conduction EDC, together with the peak
positions predicted by Eq.~\eqref{eq:split_positions}.
Their separation exhibits a square-root
onset at $s_{\rm pk}$.
This is a bifurcation of real-frequency
spectral extrema, not a splitting of
complex poles: the generator remains
at exactly the same EP throughout
the reservoir interpolation.

We next examine the momentum dependence at fixed
$|P_0|=30$ meV and fixed reservoir rates.
Unlike the reservoir interpolation, which changes
the occupied spectra at a fixed non-Hermitian
generator, varying momentum changes the band
detuning and hence the complex eigenvalues
$\lambda_\pm(k)$ of Eq.~\eqref{eq:eigen}.
Their discriminant is
\begin{align}\label{eq:momentum_discriminant}
\mathcal S^2(k)
=&\big[
\epsilon_c(k)-\epsilon_v(k)-\Om
-i(\gamma_c-\gamma_v)
\big]^2+4|P_0|^2.
\end{align}
It vanishes at $k=\pm k_\star$ and varies
linearly with $k\mp k_\star$ near either EP.
Consequently, the eigenvalue splitting
$\mathcal S(k)\propto\sqrt{k\mp k_\star}$
is continuous but non-differentiable at the EP.

The poles of the rotating-frame retarded
Green's function are the eigenvalues
$\lambda_\pm(k)$ of $\mathsf h(k)$.
According to Eq.~\eqref{eq:labG}, the
corresponding poles of the 
conduction Green's function are shifted
by $\Om/2$.
Their real parts are therefore
\begin{align}\label{eq:momentum_poles}
\mathrm{Re}\left[\lambda_\pm(k)+\frac{\Om}{2}\right]
=&\frac{
\epsilon_v(k)+\epsilon_c(k)+\Om}{2}
\pm\frac{\mathrm{Re}\,\mathcal S(k)}{2}.
\end{align}
The square-root nonanalyticity of the eigenvalue
splitting is inherited by the individual
eigenmode-resolved contributions, but cancels
in their sum, leaving the full spectral matrix
smooth across the EPs, as discussed above.
In addition, the positive decay rates
$\gamma_v,\gamma_c$ keep all complex poles
strictly below the real-frequency axis.
Consequently, the retarded Green's function
has no real-frequency singularities, and
the real-frequency spectral functions
remain smooth.

\begin{figure*}[t]
\centering
\includegraphics[width=1\textwidth]
{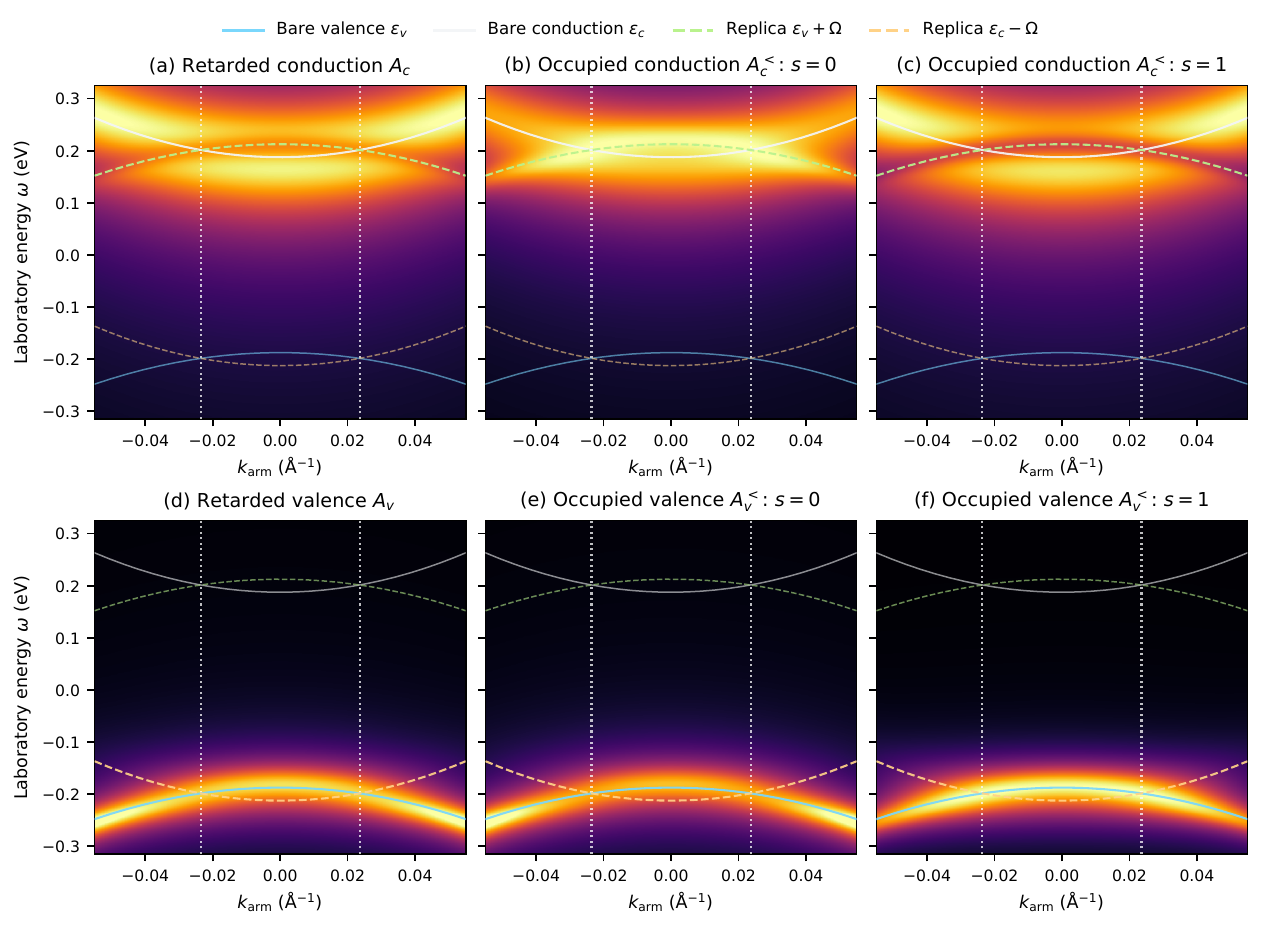}
\caption{
Momentum-resolved spectra at fixed
$|P_0|=30$ meV across the two EPs
at $k=\pm k_\star$.
(a) Total conduction spectral function $A_c$.
(b,c) Occupied conduction spectra $A_c^<$
for $s=0$ (configuration A) and
$s=1$ (configuration B), respectively.
(d) Total valence spectral function $A_v$.
(e,f) Corresponding occupied valence spectra
$A_v^<$ for $s=0$ and $s=1$, respectively.
All panels share the same
energy axis.
Solid and dashed curves indicate the bare
band dispersions and their one-photon Floquet
replicas, respectively.
Vertical dotted lines mark the EPs at
$k=\pm k_\star$.
}
\label{fig:momentum}
\end{figure*}

Figure~\ref{fig:momentum}(a-f) compares the
momentum-resolved total and occupied spectra
for the two reservoir configurations.
All panels use a common absolute
energy $\om$, unlike the band-relative
EDC energies in Fig.~\ref{fig:reservoir}.
The bare dispersions $\epsilon_v(k)$ and
$\epsilon_c(k)$ are shown together with
their one-photon Floquet replicas
$\epsilon_v(k)+\Om$ and $\epsilon_c(k)-\Om$.
The valence replica contributes to the
conduction projection, while the conduction
replica contributes to the valence projection.
Consequently, spectral features may follow
the photon-dressed replica of the opposite
band rather than the corresponding bare
band dispersion.

The upper row of Fig.~\ref{fig:momentum}
shows the conduction spectra.
As shown in panel (a), the total conduction
EDC remains double-peaked near the two EPs
at $k=\pm k_\star$.
At the EPs, its maxima are located at
$\om-\epsilon_c\simeq\pm35.36$ meV,
even though the two complex poles have
coalesced.
The occupied spectra in panels (b,c)
exhibit a different behavior.
Configuration A ($s=0$) gives a single
maximum near the EP, whereas configuration
B ($s=1$) produces two separated maxima.
Since both configurations share the same
retarded Green's function, these differences
arise entirely from the reservoir-dependent
electronic populations.

The lower row shows the corresponding
valence spectra.
In contrast to the conduction projection,
the total valence EDC in
Fig.~\ref{fig:momentum}(d) remains
single-peaked near the EPs.
The occupied valence spectra in panels
(e,f) are also single-peaked for both
reservoir configurations, although their
spectral weights are redistributed.
Thus, the same EP can be associated with
different peak structures in the valence
and conduction projections, while the
occupied spectra exhibit an additional
dependence on the reservoir populations.

For the complementary reservoir
configurations, the occupied spectra satisfy
$A_\mu^<(\om,k;0)+A_\mu^<(\om,k;1)
=A_\mu(\om,k)$ at every momentum.
At the interpolation midpoint $s=1/2$,
the injection and removal matrices are equal,
giving $A_\mu^<(\om,k)=A_\mu(\om,k)/2$.
Hence, the occupied and total spectra have
identical lineshapes in this case.

% The occupied conduction spectrum of
% configuration A also illustrates that
% a change in the number of spectral peaks
% need not occur at an EP.
% Although it is single-peaked near
% $k=\pm k_\star$, an additional maximum
% emerges at a larger momentum,
% \begin{align}\label{eq:delta_peak_momentum}
% &\epsilon_c(k_{\rm pk})
% -\epsilon_v(k_{\rm pk})-\Om
% \simeq38.81~\mathrm{meV},
% \nonumber\\
% &|k_{\rm pk}|
% \simeq0.03766~\text{\AA}^{-1}
% \neq k_\star.
% \end{align}
% This onset is determined by
% $\partial_\om A_c^<=0$ and
% $\partial_\om^2 A_c^<=0$.
% It represents a bifurcation of
% real-frequency spectral maxima at
% momenta where the non-Hermitian generator
% is not defective.

These results demonstrate that the
coalescence of complex poles does not
necessarily imply the merging of
real-frequency spectral peaks.
Moreover, the number of occupied peaks
depends on the reservoir populations
and can change without modifying the
underlying EPs.
Consequently, neither the number of
photoemission peaks nor their splitting
provides, by itself, an unambiguous
signature of an EP.

We conclude that a more reliable identification of EPs
through ARPES would require analyzing
the full momentum- and band-resolved
spectral lineshapes, including their
linewidths and relative spectral weights,
rather than tracking peak positions alone.
Combined with a suitable Green's function
model, such measurements could help
constrain the underlying complex poles
and test the conditions for their
coalescence.

\section{Conclusions}
\label{sec:concl}

We have investigated the relation between
exceptional points (EPs) and electronic
spectral peaks using an exact periodic
steady-state solution of a driven two-band
system coupled to Lindblad reservoirs.
Our results reveal two distinct sources of
ambiguity in identifying EPs through
photoemission spectroscopy.
First, the coalescence of complex poles
at an EP does not necessarily imply the
merging of peaks in the total spectral
function.
Second, the occupied spectrum depends
additionally on the electronic populations,
which can be controlled independently of
the retarded spectral structure.
In particular, varying the partition
between injection and removal at fixed
total broadening preserves the
non-Hermitian generator, its EPs, and
the entire total spectral function,
while modifying the occupied spectrum.

Using a black-phosphorus model,
we demonstrated these effects in
momentum-resolved spectra.
At an EP, the total conduction spectrum
can retain two distinct peaks even though
the complex poles have coalesced.
Furthermore, complementary reservoir
configurations can produce either one
or two occupied conduction peaks at
the same EP, without changing the
total electron occupation at the
exceptional momentum.
Thus, neither the number of spectral
peaks nor their splitting provides,
by itself, an unambiguous signature
of an EP.

These findings highlight the importance
of distinguishing complex poles,
real-frequency spectral maxima, and
occupation-dependent photoemission
intensities.
A more reliable spectroscopic
identification of EPs should therefore
combine momentum- and band-resolved
spectral lineshapes, linewidths, and
occupation effects, rather than relying
on peak counting alone.
In interpreting experimental spectra,
one should also account for photoemission
matrix elements and finite probe duration,
which affect the measured intensity
\cite{Boschini2020,Na2023}.
Together with a suitable Green's function
model, such information may help constrain
the underlying complex poles and test
the conditions for their coalescence.

Our conclusions are based on an idealized
quadratic Markovian model.
Quantitative comparisons with experiments
will require realistic electronic
self-energies and reservoir occupations,
as well as accounting for photoemission
matrix elements and finite pump-probe
resolution.

\acknowledgments

We acknowledge funding from Ministero Universit\`a e 
Ricerca PRIN under grant agreement No. 2022WZ8LME, 
from INFN through project TIME2QUEST, 
from European Research Council MSCA-ITN TIMES under grant agreement 101118915, 
and from Tor Vergata University through project TESLA.

\bibliography{references}

\end{document}